\pdfoutput=1
\documentclass[a4paper,11pt]{article}
\usepackage{jheppub}
\usepackage{orcidlink}
\graphicspath{{figures/}}
\newcommand{\GeV}{\,\mathrm{GeV}}

\title{\boldmath Long-lived dark vectors from $Z$ decays through a Chern--Simons portal at FCC-ee}
\author[a]{Duong Van Loi\,\orcidlink{0000-0002-5537-1584}}
\author[a,b]{and Van Que Tran\,\orcidlink{0000-0003-4643-4050}}

\affiliation[a]{Phenikaa Institute for Advanced Study, Phenikaa University, Nguyen Trac, Duong Noi, Hanoi 100000, Vietnam}
\affiliation[b]{Physics Division, National Center for Theoretical Sciences, National Taiwan University, Taipei 106319, Taiwan}

\emailAdd{loi.duongvan@phenikaa-uni.edu.vn}
\emailAdd{vqtran@phys.ncts.ntu.edu.tw}

\abstract{Two massive dark vectors, $C$ and $D$, can couple to the Standard Model via the dimension-four Chern--Simons operator $\kappa\,\epsilon^{\mu\nu\rho\sigma}B_{\mu\nu}C_\rho D_\sigma$, generated by integrating out heavy fermions that are vector-like under the Standard Model gauge group. This interaction allows for the production of dark vectors in $Z$-boson decays. In the presence of small kinetic mixings with hypercharge, both dark vectors can decay to Standard Model particles at macroscopic distances, giving rise to a distinctive signature with two displaced vertices. We investigate the sensitivity to this signature at the Tera-$Z$ run of FCC-ee. We evaluate the displaced-vertex acceptance of an IDEA-like tracker semi-analytically and estimate the backgrounds arising from weak decays of Standard Model particles and interactions with the tracker material. For favorable values of the kinetic mixings and a benchmark mass splitting between the two dark vectors, we find that FCC-ee can probe $|\kappa|/M_C$ down to approximately $10^{-7}\,\mathrm{GeV}^{-1}$ for a mass $M_C$ of the lighter vector between about 1 and 36\,GeV. This substantially improves upon existing constraints and extends the projected reach of the high-luminosity LHC by about an order of magnitude. We further show that, if a signal is seen, the production-angle distribution can help to discriminate between the dimension-four Chern--Simons operator and a benchmark dimension-six interaction involving the gauge-field strengths.}


\begin{document}
\maketitle
\flushbottom

\section{Introduction}
\label{sec:intro}

A dark sector that is neutral under the Standard Model (SM) gauge group can still couple to it through the hypercharge field strength. The best-known scenario is kinetic mixing of a dark photon with hypercharge. Another scenario involves two dark vectors through a generalized Chern--Simons operator
\begin{equation}
\mathcal{L}\supset\kappa\,\epsilon^{\mu\nu\rho\sigma}B_{\mu\nu}C_\rho D_\sigma,
\label{eq:op}
\end{equation}
which couples the hypercharge field strength $B_{\mu\nu}$ to two massive vectors $C$ and $D$ of two different dark U(1) groups~\cite{Dudas:2009uq,Farzan:2012kk,Domingo:2013tna}. We call this interaction the Chern--Simons portal. The coupling $\kappa$ is dimensionless. Such terms appear when heavy fermions that are chiral under the dark groups acquire their masses from different Higgs fields, and the mixed anomaly is split between them~\cite{Anastasopoulos:2006cz,Antoniadis:2009ze,Dudas:2009uq,Dudas:2012pb}. The resulting $\kappa$ does not decouple as the fermion masses grow at fixed vacuum expectation values, as long as the Yukawa couplings stay perturbative~\cite{Dudas:2009uq,Dedes:2012me}.

Two properties of the operator favor a search at the $Z$ pole. First, it produces dark vectors without any kinetic mixing. For light dark vectors the $Z$ decays to $CD$ with a width proportional to $\kappa^2(M_C^{-2}+M_D^{-2})$, because one of the two daughters is longitudinal~\cite{Domingo:2013tna}.\footnote{In the $Z$ rest frame the amplitude is proportional to the triple product of the three polarization vectors. The longitudinal polarizations of $C$ and $D$ both point along the decay axis, so the product vanishes when both daughters are longitudinal.} Second, the heavier dark vector decays as $D\to C\gamma$ with a width that scales as the cube of the mass splitting. A small splitting gives a long $D$ lifetime.

Reference~\cite{Dudas:2009uq} derived the operator from heavy fermions that are charged under hypercharge and two dark groups. The same structure with the $Z$ boson in place of one dark vector was studied in refs.~\cite{Antoniadis:2009ze,Dudas:2012pb}. Models of vector dark matter use the operator with two dark vectors~\cite{Farzan:2012kk,Farzan:2014foo}. Reference~\cite{Domingo:2013tna} derived the widths of $Z\to CD$ and $D\to C\gamma$ and bounded $\kappa$ with the $Z$ width, $\Upsilon$ decays and $B\to K$ plus missing energy. The best of these bounds are near $\kappa/M_C\sim10^{-3}\GeV^{-1}$, where $M_C$ is the mass of the lighter dark vector $C$. The same longitudinal enhancement appears for vectors coupled to anomalous or non-conserved currents~\cite{Dror:2017ehi,Dror:2017nsg}. Generalized Chern--Simons terms have been studied in models with anomalous U(1) groups and at colliders~\cite{Coriano:2005own,Kumar:2007zza}.

The dark vectors $C$ and $D$ can also mix kinetically with hypercharge through a small parameter $\epsilon$. As a result, they decay to pairs of SM fermions or to hadrons, which we call SM pairs, and can travel macroscopic distances first. For a mass of 3\,GeV the laboratory decay length is about 10\,m at $\epsilon=10^{-7}$ and 10\,cm at $\epsilon=10^{-6}$. Heavier dark vectors need smaller $\epsilon$ for the same length. The two couplings then play separate roles. The production rate is set by $\kappa$ alone. The lifetime of $C$ depends only on $\epsilon$, and that of $D$ on both couplings. In other models, dark photons produced without $\epsilon$ likewise give enhanced long-lived signals at the LHC and at its far detectors~\cite{Du:2019mlc,Du:2021cmt,Chen:2026xue}. The heavier dark vector $D$ decays either directly to an SM pair or to $C\gamma$, followed by the decay of this second $C$. Each event can therefore have two displaced vertices, from $C$ and $D$ or from the two $C$ vectors.

To our knowledge, the long-lived regime of the operator~\eqref{eq:op}, with two vectors that both decay visibly, has not been worked out for a $Z$ factory. Several studies address related signatures. Reference~\cite{doAmaralCoutinho:2026orm} treats two dark vectors with dimension-six field-strength operators, a stable lighter vector and prompt decays at the LHC. References~\cite{Bondarenko:2019tss,Nourbakhsh:2025ryc} study displaced vertices from a single vector with a Chern--Simons coupling at the high-luminosity LHC (HL-LHC), produced in $W$ decays or in association with a $W$ boson. Reference~\cite{Gorkavenko:2024ivy} considers a long-lived vector of GeV mass with Chern--Simons couplings to the electroweak bosons. Dark-sector signals at future $e^+e^-$ colliders and exotic $Z$ decays at $Z$ factories have been studied in many models, for example in refs.~\cite{Liu:2017zdh,Jodlowski:2024ayf,AreyunaC:2026ids,Chen:2025hbh,Bhattacherjee:2025dlu}. Reference~\cite{Drewes:2025ocf} gives analytic estimates of the yield of long-lived particles at future $Z$ factories, for heavy neutral leptons and axion-like particles. The decay of the $Z$ to three light vectors through a light scalar is studied in ref.~\cite{Nomura:2024bsz}, and displaced photons from a dark photon that decays to an axion-like particle and a photon in ref.~\cite{Zorbilmez:2026sol}.

We estimate how far a search for two displaced vertices from $Z\to CD$ at the electron-positron stage of the Future Circular Collider (FCC-ee) can probe $\kappa$. Its run around the $Z$ pole is called Tera-$Z$. In the baseline scenario it produces $6\times10^{12}$ $Z$ bosons in four years, summed over four interaction points and over runs at 88, 91 and 94\,GeV~\cite{FCC:2025lpp}. We treat all of them as produced at the $Z$ peak. We use the exact widths and a semi-analytic acceptance for an IDEA-like detector, and we estimate the backgrounds from weak decays of SM particles and from interactions in the detector material.

We find that a search for two displaced vertices reduces the background from weak decays to below 0.05 events. Interactions in the detector material are the larger background. We estimate about one background event in total and include two in our limits. A search for a single displaced vertex would keep about $2\times10^4$ background events, so we take the two-vertex search as our baseline. For two dark vectors of nearly equal mass and equal lifetime Tera-$Z$ can then probe branching ratios of the $Z$ down to about $6\times10^{-12}$. We compare the result with LEP, BaBar, Belle~II and our recasts of LHC searches. For the most favorable values of $\epsilon$, Tera-$Z$ can probe $\kappa/M_C$ down to about $7\times10^{-8}\GeV^{-1}$. At five values of $M_C$ between 1.9 and 30\,GeV this limit is more than 50 times stronger than our recast of a current CMS displaced-dimuon search and at least 8 times stronger than its extrapolation to the HL-LHC.

The signal events also allow a test of the operator, because it predicts a characteristic distribution of the production angle. We ask whether Tera-$Z$ could tell the Chern--Simons portal from a dimension-six field-strength interaction, which produces the same final states. The comparison uses one dimension-six benchmark with fixed coefficients. With about 50 selected two-vertex events, masses between 1 and 12\,GeV and splittings up to half of $M_C$, the angular distribution alone separates them at 2.6 to 3.3$\sigma$. Appendix~\ref{app:uv} gives a minimal anomaly-free ultraviolet (UV) completion.

\section{Production and decay}
\label{sec:model}

We take $M_C<M_D$ and write $\Delta=M_D-M_C$. After electroweak symmetry breaking one can write the hypercharge field strength as $B_{\mu\nu}=c_WF_{\mu\nu}-s_WZ_{\mu\nu}$, where $F_{\mu\nu}$ and $Z_{\mu\nu}$ are the field strengths of the photon and the $Z$ boson. The cosine and sine of the weak mixing angle are $c_W$ and $s_W$. With this, the operator~\eqref{eq:op} couples $CD$ to the photon and to the $Z$. Consider a vector of virtuality $q^2$ that couples to $CD$ with strength $k$, where $k=\kappa c_W$ for the photon and $k=-\kappa s_W$ for the $Z$. The polarization-summed squared amplitude for its decay to $CD$ is
\begin{equation}
\sum|\mathcal{M}|^2=8k^2\biggl[q^2+\frac{(q^2+M_C^2-M_D^2)^2}{4M_C^2}+\frac{(q^2+M_D^2-M_C^2)^2}{4M_D^2}\biggr].
\label{eq:msq}
\end{equation}
The partial width of the $Z$ is then
\begin{equation}
\Gamma(Z\to CD)=\frac{\kappa^2s_W^2p}{3\pi}\left(1+\frac{E_C^2}{M_C^2}+\frac{E_D^2}{M_D^2}\right),
\label{eq:GZ}
\end{equation}
where $p$ is the magnitude of the three-momentum of $C$, equal to that of $D$, and $E_C$ and $E_D$ are the energies of $C$ and $D$ in the $Z$ rest frame. For light dark vectors, $\Gamma\simeq\kappa^2s_W^2m_Z^3(M_C^{-2}+M_D^{-2})/(24\pi)$, and the branching ratio (BR) is
\begin{equation}
\mathrm{BR}(Z\to CD)\simeq1.9\times10^{3}\,\left(\frac{\kappa}{M}\right)^2\GeV^2
\label{eq:BR}
\end{equation}
for $M_C\simeq M_D=M$. The doubly longitudinal amplitude vanishes, so the growth comes from one longitudinal daughter at a time.
At the $Z$ pole, photon exchange $e^+e^-\to\gamma^*\to CD$ adds about 0.7\% to the production cross section of $CD$, and its interference with the $Z$ amplitude vanishes on resonance. Processes with an intermediate $C$ or $D$, such as $e^+e^-\to C^*\to D\gamma$, need the kinetic mixing of $C$ or $D$ with hypercharge. Relative to the signal, their rate is suppressed by the square of the kinetic mixing parameter for any size of $\kappa$, and these processes have no $Z$ resonance. We neglect both effects.

The same function~\eqref{eq:msq} at $q^2=0$ gives the width~\cite{Domingo:2013tna}
\begin{equation}
\Gamma(D\to C\gamma)=\frac{\kappa^2c_W^2(M_D^2-M_C^2)^3}{24\pi M_D^3}\left(\frac{1}{M_C^2}+\frac{1}{M_D^2}\right),
\label{eq:Gg}
\end{equation}
which becomes
\begin{equation}
\Gamma(D\to C\gamma) \simeq \frac{2\kappa^2c_W^2\Delta^3}{3\pi M^2}
\end{equation}
for $\Delta\ll M$.

We add kinetic mixing $-(\epsilon_Y/2)B_{\mu\nu}V^{\mu\nu}$ for $V=C,D$ and quote $\epsilon=c_W\epsilon_Y$. A Stueckelberg mass mixing with hypercharge~\cite{Kors:2004dx,Du:2019mlc} gives the same couplings to SM fermions at first order in the mixing, so our results also apply to it. Both dark vectors then couple to the electromagnetic current with strength $\epsilon e$, as a dark photon does. The dark vectors also mix with the $Z$, by an amount that grows with their mass. This adds a coupling to the weak neutral current, which charged leptons also carry.
Below 10\,GeV we take the widths and branching ratios of the dark vectors from the data-driven DarkCast tables~\cite{Ilten:2018crw}. Above 10\,GeV we use quarks and leptons with QCD corrections and the couplings that include the mixing with the $Z$. We do not resolve the $\Upsilon$ resonances. A dark vector within about one resonance width of an $\Upsilon$ state would mix with it, which affects only narrow mass windows.

We assume $\epsilon_C=\epsilon_D=\epsilon$ in our benchmarks. In the UV example of appendix~\ref{app:uv} the two mixings come from different fermion mass splittings and need not be equal. Section~\ref{sec:reach} shows how the reach changes when they differ. The total $D$ width is $\Gamma_D=\Gamma(D\to C\gamma)+\Gamma_\epsilon(D)$, where $\Gamma_\epsilon(D)$ is the width to SM fermions and hadrons through kinetic mixing. We call $f_\gamma$ the branching ratio of $D\to C\gamma$. In the reach and in table~\ref{tab:bench} it also includes the Dalitz decays $D\to C\ell^+\ell^-$ with $\ell=e,\mu$.

We cross-checked eqs.~\eqref{eq:msq}--\eqref{eq:Gg} numerically with explicit polarization vectors and against \textsc{MadGraph5\_aMC@NLO}~\cite{Alwall:2014hca} with a UFO model of eq.~\eqref{eq:op}.

\section{Signal acceptance}
\label{sec:signal}

\begin{figure}[t]
\centering
\includegraphics[width=0.8\textwidth]{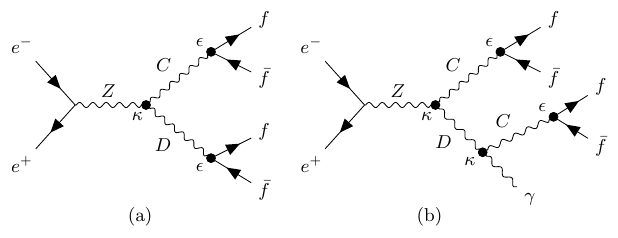}
\caption{Feynman diagrams of topology A (a) and topology B (b). The fermions $f$ are SM leptons and quarks.}
\label{fig:topo}
\end{figure}

Every $Z\to CD$ event contains two or three dark vectors, and each of them can be long-lived. The primary $C$ decays to an SM pair. The $D$ decays either to an SM pair or to $C'\gamma$, and then $C'$ decays to an SM pair. Here we denote by $C'$ the $C$ from the decay of $D$. We call the point where a long-lived dark vector decays to charged particles, reconstructed from their tracks, a displaced vertex. We call topology A the events with a $C$ vertex and a $D$ vertex, and topology B the events with a $C$ vertex and a $C'$ vertex. Both can appear in the tracker as two displaced vertices. Topology B also contains the photon from $D\to C'\gamma$, which our selection does not use. Figure~\ref{fig:topo} shows both topologies.

\subsection{Decay geometry}

We compute the acceptance without event sampling. A particle with laboratory decay length $\lambda$ decays inside a fiducial region with probability
\begin{equation}
P=\int_{l}^{l'}dx\,\frac{e^{-x/\lambda}}{\lambda}=e^{-l/\lambda}-e^{-l'/\lambda},
\label{eq:P}
\end{equation}
where $l$ and $l'$ are the distances from its production point to the points where it enters and leaves the region. For the two-body decay $Z\to CD$ the only free variable is the production angle $\theta$ between $C$ and the beam axis in the $Z$ rest frame. We average over this angle with Gauss--Legendre quadrature, using its distribution from section~\ref{sec:opdim}.

The fiducial region models the IDEA tracker~\cite{FCC:2025lpp}. A vertex must lie at transverse radius $r_{xy}<2$\,m, $|z|<2$\,m and within 1.5\,m of the interaction point. The last condition approximates the requirement that enough drift-chamber layers follow the vertex to reconstruct its tracks. In IDEA the reconstruction efficiency for $K_S\to\pi^+\pi^-$ stays above 80\% within this distance~\cite{FCC:2025lpp}. This condition is our choice, and it is more restrictive than the full tracker volume. The sphere of radius 1.5\,m lies inside the IDEA cylinder, so the sphere alone sets the outer boundary. We also compute a variant for CLD, another detector concept for FCC-ee~\cite{FCC:2025lpp}, with $r_{xy}<0.4$\,m, $|z|<1$\,m and the same 1.5\,m distance. There the cylinder lies inside the sphere and sets the outer boundary. Signal regions add a minimum transverse radius $r_{\min}$. The primary $C$ and $D$ start at the interaction point and fly back to back. The production angle $\theta$ is the polar angle of $C$, and that of $D$ is $\pi-\theta$. The distances in eq.~\eqref{eq:P} are the same for both,
\begin{equation}
\begin{aligned}
l&=\frac{r_{\min}}{\sin\theta},\\
l'&=\begin{cases}1.5\,{\rm m} & {\rm IDEA},\\
\min\!\big(\frac{0.4\,{\rm m}}{\sin\theta},\frac{1\,{\rm m}}{|\cos\theta|}\big) & {\rm CLD},\end{cases}
\end{aligned}
\label{eq:l1}
\end{equation}
and a dark vector misses the region if $l>l'$.

For the dark vector $C'$ from $D\to C'\gamma$, the flight path starts at the $D$ decay point. This point need not lie in the fiducial region, because the selection does not use the photon. We therefore integrate it over the whole flight of $D$. We take the decay $D\to C'\gamma$ as isotropic in the $D$ frame. The spin correlation with the production changes the acceptance of SR2 by about 1\% or less for $M_C$ up to 12\,GeV and $\Delta/M_C$ up to 2, and we include it in section~\ref{sec:opdim}. We integrate over the polar angle of $C'$ in this frame with Gauss--Legendre quadrature and over its azimuth with equally spaced points. The distances $l$ and $l'$ follow from the intersections of the flight path of $C'$ with the cylinders, the sphere and the planes of constant $|z|$. Such a $C'$ can leave the region through the inner cylinder and enter it again. We then apply eq.~\eqref{eq:P} to each crossing, with $l$ and $l'$ its entry and exit distances, and add the two. The second crossing changes the acceptance by less than 1\% at the masses and splittings we tested.

\subsection{Vertex selection}

Each displaced vertex is classified according to its associated tracks, which are required to satisfy $p>1\GeV$ and $|\cos\theta_{\rm tr}|<0.95$, where $\theta_{\rm tr}$ is the polar angle of the track. In this analysis, we define a hadronic vertex as a vertex with at least two tracks and a combined invariant mass greater than a threshold $m$, expressed in GeV. We denote such a vertex as HAD$m$. The invariant mass needs a mass for each track. The tracker measures the momentum, and we do not assume that hadrons are identified. We therefore give every track the mass of the pion, the most common charged hadron. For kaons and protons this underestimates the vertex mass. As discussed in section~\ref{sec:bkg}, we adopt two mass thresholds, $m=1.2$ and $2.0$\,GeV, depending on the number of reconstructed displaced vertices in the signal region. For the signal region requiring two reconstructed displaced vertices, we impose $m=1.2$\,GeV to reject SM background vertices originating from $K_S$ and $\Lambda$ decays, as well as partially reconstructed charm decays. For the signal region requiring only one reconstructed displaced vertex, a more stringent threshold of $m=2.0$\,GeV is imposed to further suppress backgrounds from charm decays.

Similarly, we define a leptonic vertex, denoted as LL$m$, as a vertex with exactly two tracks, identified as an electron or muon pair of opposite sign. The invariant mass of the pair must be greater than $m$ and lie outside the $\pm 0.1\GeV$ windows around the $J/\psi$ and $\psi(2S)$ resonances. We use $m=0.25$\,GeV in the signal region with two vertices and $m=0.6$\,GeV in the one with a single vertex. For dilepton invariant masses below 0.6\,GeV, we also require the vertex momentum to exceed 15\,GeV to suppress soft lepton pairs originating from kaon decays. Since dilepton vertices with invariant masses above the hadronic mass threshold also satisfy the hadronic selection, the $J/\psi$ and $\psi(2S)$ vetoes do not affect the overall event yields.

We call $\epsilon_{{\rm sel},V}$ the probability that the decay of a dark vector $V$ passes these requirements. It depends on the mass, momentum and direction of $V$. We tabulate it from the branching ratios of section~\ref{sec:model} and from isotropic two-body decays in the parent frame, without spin correlations. We test this approximation for leptonic decays. The decay angle $\theta^*$ in the parent frame follows $\sin^2\theta^*$ for a longitudinal vector and $1+\cos^2\theta^*$ for a transverse one, and the track requirements depend on it. In this model one daughter of the $Z$ is mostly longitudinal and the other transverse. Weighting the two distributions with the helicity fractions from eq.~\eqref{eq:msq} changes the leptonic vertex acceptance by at most 2\% relative to isotropic decays.

For hadronic final states the number of charged tracks and their invariant mass come from simulated decays of a dark vector to hadrons. The angular requirement is applied to an isotropic two-body decay of the parent. Compared with the tracks of the simulated decays, this lowers the efficiency of a hadronic vertex by about 2\% at a dark vector mass of 5\,GeV and by about 10\% above 10\,GeV, so our limits are slightly conservative there. For $\tau^+\tau^-$ final states we combine the hadronic and leptonic selections as independent probabilities. In the leptonic part we require only an opposite-sign electron or muon pair, without the pair-mass threshold and the $J/\psi$ and $\psi(2S)$ vetoes. This part contributes at most 1\% of $\epsilon_{{\rm sel},V}$. For the hadronic selection with $m=1.2$\,GeV we let the efficiency rise linearly from zero at a parent mass of 1.2\,GeV to its value at 2\,GeV. This is because exclusive hadronic channels dominate below 2\,GeV, where the hadronization model is not reliable.

To our knowledge no FCC-ee efficiency has been published for displaced vertices from such boosted pairs. We therefore assume that a vertex is reconstructed with an efficiency $\epsilon_v=0.6$, which we call the vertex efficiency. This is below the $K_S$ efficiency quoted above. For decays of heavy neutral leptons with a mass of 45\,GeV, a fast simulation of an IDEA-like detector finds efficiencies above 90\% up to $r_{xy}=1.5$\,m, with at least three tracks per vertex~\cite{Kriewald:2025eiy}. We vary $\epsilon_v$ between 0.4 and 0.8 in section~\ref{sec:reach}.

\subsection{Event acceptance}

The expected signal yield in a given signal region is
\begin{equation}
N=N_Z\,\mathrm{BR}(Z\to CD)\,A,
\label{eq:N}
\end{equation}
where $N_Z=6\times10^{12}$~\cite{FCC:2025lpp} and $A$ denotes the signal acceptance. For a given dark vector $V$, we define the single-vertex acceptance as $a_V=\epsilon_v\,\epsilon_{{\rm sel},V}\,P_V$, where $P_V$ is given by eq.~\eqref{eq:P}, with $\lambda$ being the decay length of $V$ in the laboratory frame. In the case of $C'$, the product is averaged over the decay position of $D$ and the emission direction of $C'$, accounting for the dependence of both $\epsilon_{{\rm sel},C'}$ and $P_{C'}$ on the $C'$ kinematics. We consider two signal regions, as detailed in section~\ref{sec:bkg}: SR1 requires at least one reconstructed displaced vertex, while SR2 requires two reconstructed displaced vertices in opposite hemispheres. The corresponding signal acceptances are given by
\begin{align}
A_{\rm SR1}&=\big\langle(1-f_\gamma)\,[1-(1-a_C)(1-a_D)]+f_\gamma\,[1-(1-a_C)(1-a_{C'})]\big\rangle,\nonumber\\
A_{\rm SR2}&=\big\langle(1-f_\gamma)\,a_Ca_D+f_\gamma\,a_Ca_{C'}\big\rangle,
\label{eq:A}
\end{align}
where $\langle\cdots\rangle$ is the average over the production angle. Each region uses its own minimum radius and vertex selection in $a_V$. In $A_{\rm SR2}$ the momenta of the two decaying dark vectors must also point into opposite hemispheres, and for $C'$ this requirement is part of the average. All topology A events pass, because $C$ and $D$ are back to back. In topology B most events pass at our benchmarks, because $C'$ moves close to the direction of $D$.

We check the semi-analytic method with Monte Carlo samples that draw each decay point directly. At five test points the probabilities for one and for two decays in the fiducial region differ by at most $4\times10^{-4}$. This tests the geometry, with constant vertex efficiencies. Samples that include the vertex selection agree within 2\%.

\section{Signal regions and backgrounds}
\label{sec:bkg}

\subsection{Signal regions}

The fiducial region of section~\ref{sec:signal} describes where the detector can reconstruct a vertex. The signal regions add a minimum transverse radius, which we choose to suppress the background. The background falls steeply with radius because heavy-flavor hadrons have proper decay lengths $c\tau$ below 0.5\,mm. Studies of long-lived particles at FCC-ee often assume zero background. A simulated search for Higgs decays at 240\,GeV requires two displaced vertices and finds no background event~\cite{Ripellino:2024iem}. The $Z$ pole run has about $4\times10^{12}$ hadronic $Z$ decays. There a single vertex close to the beam line is not free of background without further cuts, because weak decays and interactions in the material are too frequent.

Our baseline is therefore SR2, which requires two vertices in opposite hemispheres, each at $r_{xy}>6$\,cm and each HAD1.2 or LL0.25, in an event that passes the prompt-track veto. This veto rejects every event that contains a prompt track. A prompt track has hits in the inner vertex layers, which lie below 4\,cm, and points back to the interaction point within 2\,mm. It also has $p_T>0.1\GeV$ and $|\cos\theta_{\rm tr}|<0.97$. Both vertices must also pass the layer veto, which we define below. The second vertex suppresses the background from weak decays and from interactions, so SR2 can use a smaller radius and lower mass thresholds than a search for one vertex. The lower thresholds extend the reach to lighter dark vectors. The events of SR2 are also the sample for the analysis of section~\ref{sec:opdim}.

SR1 requires at least one vertex at $r_{xy}>10$\,cm that is HAD2.0 or LL0.6, also with the prompt-track veto. It keeps the events in which only one of the dark vectors gives a selected vertex. In exchange it is more exposed to interactions in the detector material, which leave about $2\times10^4$ events in SR1 (table~\ref{tab:bkg}). We therefore show SR1 only as an optimistic case.

In the background sample the hemispheres are defined by the hardest weakly decaying particle whose charged decay products have an invariant mass above 1\,GeV or contain two leptons. An analysis would use the thrust axis. An independent calculation that does so finds the same SR2 background from charm decays within the errors.

Hadronic $Z$ decays almost always have prompt tracks. In a signal event of SR2 both visible vertices lie beyond 6\,cm, and most of their tracks leave no hits in the inner vertex layers. Some tracks from heavy and slow dark vectors go backward and reach these layers, but none of them points back to the interaction point within 2\,mm in samples of 5000 events at each mass point of table~\ref{tab:bench}. A signal event can still fail the veto when $D$ has a Dalitz decay close to the interaction point or when the photon from $D\to C'\gamma$ converts in the beam pipe or the inner layers. We estimate that this costs at most 4\% of the signal, and we neglect it. In SR1 the second dark vector can also decay before the first tracker layers. At the value of the kinetic mixing that gives the strongest limit, this happens within 1\,cm of the interaction point in about 4\% of the selected events, which we also neglect. At fixed $\epsilon$ this loss grows with the mass. A simple geometric estimate without track cuts gives a loss of about half of the selected events near $M_C=5\GeV$ for $\epsilon=10^{-6}$ and near 35\,GeV for $\epsilon=10^{-7}$, so the SR1 curves in figure~\ref{fig:reachkM} are too optimistic at large masses.

The vertex selection is the same for signal and background. Our background simulation applies the prompt-track veto to generated particles and assumes that every prompt track is found. If 5\% of these tracks were missed, the background from interactions in SR2 would grow by a factor of 1.2. If all tracks below $p_T=0.3\GeV$ were missed, it would grow by a factor of 1.6. The limits for 10 background events in table~\ref{tab:bench} cover both cases.

The layer veto applies only to SR2. It rejects every vertex that lies in or close to a detector layer, where most of the interactions take place. IDEA has silicon layers at $r_{xy}=13$ and 31.5\,cm, disks at $|z|=30.5$\,cm and beyond, and a drift chamber that starts at $r_{xy}=35$\,cm~\cite{FCC:2025lpp}. A vertex passes the layer veto if it lies in one of three zones, which contain only gas and the wires of the drift chamber. The first zone is $6<r_{xy}<12$\,cm with $|z|<29$\,cm. The second is $14<r_{xy}<30.5$\,cm with $|z|<29$\,cm. The third is $r_{xy}>36$\,cm, up to the outer boundary of the fiducial region. In eq.~\eqref{eq:P} we then add the probabilities of these zones. The layer veto costs between 24 and 28\% of the signal that passes the vertex selection at our benchmarks.

\subsection{Weak decays of SM particles}

The first background comes from weak decays of SM particles with long lifetimes. These are $b$ and $c$ hadrons, $\tau$ leptons, $K_S$, $K_L$, charged kaons, $\Lambda$ and other hyperons. We generate $8\times10^6$ $Z\to q\bar q$ and $2\times10^5$ $Z\to\tau\tau$ events with \textsc{Pythia}~8.3~\cite{Bierlich:2022pfr}. We record every weakly decaying particle with its momentum, its decay products and the flight lengths of any weakly decaying parent particles, such as the $B$ hadron that produced a charm hadron. The probability that each particle decays beyond a radius $r_{\min}$ inside the tracker is then an exponential integral, or a sum of exponentials for a particle produced in a cascade. Each particle thus enters with its decay probability instead of a count of zero or one, and the yields are scaled to the $6\times10^{12}$ $Z$ bosons of Tera-$Z$. These weights change only where particles decay, so the method cannot produce hadrons harder than those in the generated sample. The background yields are therefore sums of event weights $w$. Appendix~\ref{app:bkg} gives the details and the statistical precision.

The expected backgrounds are shown in table~\ref{tab:bkg}. For the weak decays in SR2 we find 0.045 background events before the two vetoes. The prompt-track veto lowers this number to below $10^{-3}$. Only a few simulated events contribute to this small value, so we use 0.045 events as an upper estimate. The value of 0.045 does not change with the layer veto, because the $D^\pm$ mesons decay just beyond 6\,cm and before the first detector layer. It does not change with the cut on the vertex momentum at 15\,GeV either, because that cut acts only on lepton pairs below 0.6\,GeV. The purpose of this cut is to suppress LL0.25 vertices from kaon decays. No event with two such vertices survives it in a dedicated sample, while a cut at 5\,GeV would leave about 0.1 background events (appendix~\ref{app:bkg}).

In the sample of weak decays a charged hadron that decays in flight is not counted as a prompt track, although it can leave hits in the inner layers. The decay products of $b$ and $c$ hadrons close to the interaction point are not counted either. This can only overestimate the background.

\begin{table}[t]
\centering
\renewcommand{\arraystretch}{1.15}
\begin{tabular}{lccc}
\hline
 & \textbf{vertex} & \textbf{+ prompt-track} & \textbf{+ layer}\\
\textbf{Source} & \textbf{selection} & \textbf{veto} & \textbf{veto}\\
\hline
\multicolumn{4}{c}{\textbf{SR2} (two vertices at $r_{xy}>6$\,cm)}\\
\hline
weak decays & $0.045\pm0.010$ & $<10^{-3}$ & $<10^{-3}$\\
interactions & $8\times10^6$ & $40\pm10$ & $1.8\pm0.5$\\
one of each & $\cdots$ & $\cdots$ & 0.1\\
$e^+e^-\to\gamma\gamma$ & $\cdots$ & $\cdots$ & 0.2\\
\textbf{total} & & & \textbf{2.1}\\
\hline
\multicolumn{4}{c}{\textbf{SR1} (one vertex at $r_{xy}>10$\,cm)}\\
\hline
weak decays & $0.20\pm0.03$ & $0.0017\pm0.0001$ & \\
interactions & $3\times10^9$ & $2\times10^4$ & \\
\hline
\end{tabular}
\caption{Expected number of background events at $6\times10^{12}$ $Z$ bosons, before the vertex efficiency. The first column applies the vertex selection alone, which is HAD1.2 or LL0.25 in SR2 and HAD2.0 or LL0.6 in SR1. The second column adds the prompt-track veto, and the third adds the layer veto, which SR1 does not use. SR2 needs two vertices in opposite hemispheres. They both come from weak decays, both from interactions in the material, or one from each. In the line for $e^+e^-\to\gamma\gamma$ both photons interact. Single vertices in SR1 include $B$ cascades merged into one vertex. An ellipsis marks yields that we do not quote. Errors are statistical only, and the effective number of events behind an entry can be small.}
\label{tab:bkg}
\end{table}

Most of the weak-decay background in SR2 comes from events with a $D^\pm$ meson in each hemisphere. The two decays are correlated. Let $N_1$ be the number of charm vertices that pass HAD1.2 beyond 6\,cm, and $N_{\rm had}$ the number of hadronic $Z$ decays. Independent hemispheres would give $N_1^2/(4N_{\rm had})$ events with a charm vertex in each hemisphere. The computed number of such events is 12 times this estimate, because both charm hadrons must come from the hard tail of the same $Z\to c\bar c$ event. Our calculation is done event by event and keeps this correlation, but it makes the background depend quadratically on the high-momentum tail of the charm fragmentation.

Before the prompt-track veto the leading single vertices in SR1 come from rare $D^\pm$ decays with a lepton pair and from $B$ hadrons. The yield includes $B$ hadrons whose charm daughter is reconstructed in the same vertex. These sources give the 0.20 events from weak decays in table~\ref{tab:bkg}, and 0.0017 events remain after the prompt-track veto.

Kaon decays do not contribute to these numbers, because of the choice of LL0.6 for SR1. A lepton pair from a kaon decay has a mass below the kaon mass of 0.50\,GeV and fails LL0.6. With LL0.25 instead of LL0.6, kaon decays would add about $4\times10^4$ events to SR1 before the prompt-track veto. Table~\ref{tab:bkg} does not include this number, because SR1 does not use LL0.25. Our sample is too small to determine how many of these events would pass the veto. Appendix~\ref{app:bkg} gives the details.

The default spectra of the generator are harder than the measured ones, and it produces more $D^\pm$ mesons than measured. With a softer charm fragmentation that matches the measured mean and with the measured charm fractions, the number of events with two charm vertices beyond 6\,cm falls by a factor of 3. With the DELPHI spectrum~\cite{DELPHI:2011aa} the yields of $b$ hadrons fall by a factor between 1.4 and 1.7. Our weak-decay background is therefore more likely too high than too low. We keep the default because the mean energy does not fix the spectrum near its end point, which determines the yields.

\subsection{Interactions in the detector material}

The largest background comes from hadronic interactions in the detector material. A full simulation of the ILD detector at 250\,GeV finds that such interactions and the decays of long-lived hadrons are the main sources of displaced vertices in SM events~\cite{Klamka:2024gvd}. We estimate the order of magnitude of this background at generator level, without detector response or a vertex fit. Hadrons from $Z\to q\bar q$ cross a simple model of the IDEA tracker and interact there according to the model of ref.~\cite{Sjostrand:2021dal} in \textsc{Pythia}. Appendix~\ref{app:bkg} gives the details.

With the vertex selection alone, interactions give about $3\times10^9$ background events in SR1 and $8\times10^6$ in SR2. Only $4\times10^{-5}$ of the hadronic $Z$ decays pass the prompt-track veto. This leaves about $2\times10^4$ background events in SR1 and 40 in SR2, and the layer veto lowers the number in SR2 to 1.8. These events come from hadrons that interact in the gas and the wires. The statistical error of the last number is 30\%, and the error of the model is larger.

A background event in SR2 can also combine the two sources. One vertex then comes from an interaction of a hadron in the material, and the vertex in the other hemisphere from a weak decay. After both vetoes about 900 events have a weak-decay vertex that passes the selection of SR2. The probability of an interaction vertex in a given hemisphere is $1.1\times10^{-4}$. It follows from the 1.8 events above if the two hemispheres are independent. The product of the two numbers is about 0.1 background events.

In $e^+e^-\to\gamma\gamma$ events both photons can interact with nuclei of the gas and give two vertices in opposite hemispheres. These events have no prompt track. With the measured photon-proton cross section of 0.115\,mb~\cite{Caldwell:1978yb} and the wires and air of our tracker model included, this gives about 0.2 background events in SR2. We count every such interaction as a selected vertex, so the true number is smaller.

\subsection{Background in the limits}

The background in SR2 is the sum of the contributions in the last column of table~\ref{tab:bkg}. Two interactions give 1.8 events, an interaction with a weak decay 0.1, $e^+e^-\to\gamma\gamma$ events 0.2, and two weak decays less than $10^{-3}$. The total is 2.1 events. Both displaced vertices are reconstructed with a probability of $\epsilon_v^2=0.36$, which leaves about 0.8 events. We take two background events in SR2 for our baseline limits. Relative to a search without background, they weaken the limit on $\kappa$ by a factor of 1.3. SR1 is usable only if the direction and the quality of the vertex reject these interactions, which we do not model. For its optimistic curves we count the weak decays alone.

Our calculation omits photon conversions whose reconstructed mass passes our cuts, hadrons from two-photon collisions, random track crossings, cosmic rays and beam-induced background. For lepton misidentification we have only a rough estimate from a small sample. If 1\% of the pions were identified as leptons, kaon decays would add fewer than 0.1 background events, mostly from a $K_S$ opposite to an interaction in the material. About $1.5\times10^8$ hadronic $Z$ decays pass the prompt-track veto. In them an accidental vertex can combine with another one, with an interaction or with a weak decay. Together these give less than one background event if the probability of an accidental vertex is below $2\times10^{-5}$ per hemisphere. In about $2\times10^4$ $e^+e^-\to\gamma\gamma$ events both photons convert to $e^+e^-$ pairs in the volume used by SR2. They give less than one background event if at most 0.4\% of the conversions are reconstructed with a mass above 0.25\,GeV. At an event probability near $10^{-14}$ per $Z$ none of these can be dismissed without a detector simulation. A cosmic muon crossing the tracker gives two back-to-back tracks with the wrong timing. The tracks of a boosted signal vertex are nearly collinear, so a veto on back-to-back pairs and on timing should remove cosmic muons at little signal cost. SR1 remains more exposed than SR2, because it needs only one vertex. Sidebands in radius, vertex mass and vertex quality would measure these backgrounds in data.

We therefore also give limits for 10 background events in SR2, known exactly, in table~\ref{tab:bench} of section~\ref{sec:reach}. This is five times the background that we include, but it is not a bound on the omitted processes. We also assign an upper uncertainty factor of three per vertex to the modeling of the fragmentation tail. With this factor the SR2 background from weak decays is at most about 0.4 events, small compared with the two events that we include.

\section{Existing constraints}
\label{sec:constraints}

\subsection[LEP and \texorpdfstring{$B$}{B}-factory searches]{LEP and {\boldmath$B$}-factory searches}

Several existing measurements constrain $\kappa$ through the production of $C$ and $D$. Reference~\cite{Domingo:2013tna} derived the bounds from the $Z$ width, $\Upsilon$ decays and $B$ decays for nearly equal masses $M_C\simeq M_D=M$, so its bounds on $\kappa/M$ are bounds on our $\kappa/M_C$.

The decay $Z\to CD$ adds to the $Z$ width, which the LEP experiments measured from the $Z$ line shape~\cite{ALEPH:2005ab}. Following ref.~\cite{Domingo:2013tna}, which allowed twice the measured uncertainty of the invisible width, we assume that these measurements allow about 3\,MeV for a new decay. For visible final states this is an assumption, because such decays would also enter the measured hadronic or leptonic widths. With eq.~\eqref{eq:GZ} this gives $\kappa/M_C\lesssim9\times10^{-4}\GeV^{-1}$ for $\Delta/M_C=0.3$.

Searches for invisible particles in $\Upsilon(1S)$~\cite{BaBar:2009gco} and $B$ meson decays give weaker bounds than the $Z$ width, with one exception. Below 3\,GeV the search for $\Upsilon(1S)\to\gamma+$invisible~\cite{BaBar:2010eww} gives a stronger bound by a factor of about 1.5, but it applies only when $C$ escapes the detector. When both $C$ vectors escape, the L3 limit on $Z$ decays to invisible particles and an energetic photon~\cite{L3:1997exg} gives about $10^{-4}\GeV^{-1}$ for light dark vectors with $\Delta/M_C=0.3$. We estimate that monophoton searches at BaBar~\cite{BaBar:2017tiz} could at best exclude $\kappa/M_C$ above about $9\times10^{-6}\GeV^{-1}$, with full efficiency and no background.

BaBar also searched for long-lived particles that decay to two charged tracks between 1 and 50\,cm from the beam line, with a luminosity of 489.1\,fb$^{-1}$~\cite{BaBar:2015jvu}. The published efficiencies depend on the mass, the lifetime and the transverse momentum of the particle, so we can apply the search to $e^+e^-\to\gamma^*\to CD$. We use its limits at 90\% confidence level (CL) for $e^+e^-$ and $\mu^+\mu^-$ pairs in the $\Upsilon(4S)$ sample and include the $C'$ from $D\to C'\gamma$. Each vector counts as one candidate, and we use the strongest limit from the two masses and the two lepton modes. The limit on $\kappa/M_C$ depends on $\epsilon$. For each search and at each mass, we call the value of $\epsilon$ that gives the strongest limit the best $\epsilon$. At the best $\epsilon$ the BaBar limit on $\kappa/M_C$ lies between $7\times10^{-6}$ and $3.3\times10^{-5}\GeV^{-1}$ for $M_C$ from 0.5 to 4\,GeV. The search requires the transverse momentum of the pair to point back to the interaction point within 0.01\,rad. When we include the flight of $D$ and this requirement for $C'$, these limits change by at most 3\%. The published efficiencies come from events with more tracks than ours, and we have not tested them for four-track events.

One LEP search is sensitive to a part of the signal. DELPHI searched for heavy neutral leptons $\nu_m$, including long-lived ones, and limits $\mathrm{BR}(Z\to\nu_m\bar\nu)$ to about $1.3\times10^{-6}$ at 95\% CL for masses between 3.5 and 50\,GeV~\cite{DELPHI:1996qcc}. The same limit on $\mathrm{BR}(Z\to CD)$ would mean $\kappa/M_C\approx3\times10^{-5}\GeV^{-1}$, but the efficiency for our final states is not published.

\subsection{Displaced dimuons at CMS}

Among the constraints we consider, the strongest for $M_C$ above 4.5\,GeV, except close to the $\Upsilon$ resonances, comes from displaced dimuons at the LHC. We estimate it from the CMS search at 13.6\,TeV with an integrated luminosity of 62.4\,fb$^{-1}$~\cite{CMS:2026zui}. Its dimuon triggers have low transverse momentum thresholds, and the events are recorded at a high rate with only a reduced set of trigger-level information. The search sets observed limits on $\mathrm{BR}(H\to Z_DZ_D)$ as a function of the mass and lifetime of the dark photon $Z_D$. We use the numerical limits from its HEPData record~\cite{CMS:2026hepdata}.

We recast the search with an efficiency model tested on the published CMS benchmarks. We generate $gg\to H\to Z_DZ_D$ and $q\bar q\to Z\to CD$ at 13.6\,TeV with \textsc{Pythia}~8~\cite{Bierlich:2022pfr}, decay the vectors to muon pairs, and apply the trigger and dimuon selections of ref.~\cite{CMS:2026zui} that can be emulated at generator level. A reconstruction efficiency per candidate in each of the eight displacement bins of the search absorbs the remaining detector effects. We fit it to the published acceptance times efficiency at the four benchmark masses of the hidden Abelian Higgs model between 2 and 20\,GeV. Outside this range we use the efficiencies of the nearest benchmark mass. Above 20\,GeV this is an extrapolation that the published benchmarks do not test. In the bins with a published acceptance times efficiency above 0.5\%, the model reproduces the published values, with a median ratio of 1.00. When we fit only every second lifetime and predict the others, the predictions are also consistent with the published values. The central 68\% of the ratios of predicted to published values then lie within 8 to 17\% of unity, depending on the mass.

For $Z\to CD$ we give $D$ its own lifetime and produce $C'$ at the $D$ decay point. Each dimuon counts only in its own mass window, at $M_C$ for $C$ and $C'$ and at $M_D$ for $D$. CMS masks the $K_S$, $\eta$, $\rho$, $\omega$, $\phi$, $J/\psi$, $\psi(2S)$ and $\Upsilon$ resonances, and the mass windows of its fits must not overlap the masks. It therefore gives no limits from 0.66 to 1.19, from 2.66 to 4.28 and from 8.2 to 11.9\,GeV. We call these intervals the vetoed windows.

In each remaining signal window we compare with $H\to Z_DZ_D$ at equal mean displacement. Here, the mean displacement is the average transverse distance between the interaction point and the reconstructed dimuon vertices. We match this distance because the efficiency depends on it, while the same lifetime gives different distances in the two processes. Let $\xi$ be the ratio of the efficiency for $Z\to CD$ in one window to the efficiency for $H\to Z_DZ_D$ at the same mass and mean displacement. The CMS limit at this displacement then gives
\begin{equation}
\mathrm{BR}(Z\to CD)<\frac{\sigma_H}{\xi\,\sigma_Z}\,\mathrm{BR}_{\rm lim}(H\to Z_DZ_D),
\label{eq:recast}
\end{equation}
with the cross sections $\sigma_H=\sigma(pp\to H)=59.8$\,pb, the value used in ref.~\cite{CMS:2026zui}, and $\sigma_Z=\sigma(pp\to Z)=59$\,nb. We obtain $\sigma_Z$ from the ATLAS measurement of $Z\to\ell^+\ell^-$ at 13.6\,TeV~\cite{ATLAS:2024irg}, divided by the leptonic branching ratio. Each of the two windows, at $M_C$ and at $M_D$, gives its own bound through eq.~\eqref{eq:recast}, and we keep the stronger one. Choosing the strongest of several observed limits, as we also do for BaBar, does not preserve the nominal confidence level exactly. We generate the $Z$ samples at the mass splitting of our benchmarks, $\Delta/M_C=0.3$.

The ratio $\xi$ reflects how the dimuons are shared among the mass windows. In $H\to Z_DZ_D$ both dimuons fall in the same window. When $D$ decays directly, $C$ and $D$ put one dimuon each in different windows, and $\xi$ is about 0.35 in either window at $c\tau_C=1$\,cm. When $D\to C'\gamma$ dominates, $C$ and $C'$ both fall in the window at $M_C$, and there $\xi$ is 0.6 to 0.8 for $f_\gamma=0.9$. We compute $\xi$ at each lifetime.

As an example, take $M_C=11.9\GeV$ and $M_D=15.5\GeV$. This $M_C$ is the upper edge of the vetoed $\Upsilon$ window, where the search gives limits again. The recast is strongest at $\epsilon=2.5\times10^{-7}$. There $D$ decays promptly and almost always to $C'\gamma$, while $C$ has $c\tau_C=1.6$\,cm. Only the window at $M_C$ contributes, with $\xi=0.67$, and eq.~\eqref{eq:recast} gives $\kappa/M_C<4.6\times10^{-6}\GeV^{-1}$.

The model does not reproduce the category structure of the CMS likelihood, which combines 40 dimuon and two four-muon categories. It tests the transfer from Higgs to $Z$ production only through the generator kinematics. We therefore regard the recast as approximate. It reaches $\kappa/M_C$ between $4\times10^{-6}$ and $6\times10^{-6}\GeV^{-1}$ at its best $\epsilon$ for $M_C$ between 12 and 37\,GeV. Near the end point of $Z\to CD$ we include $CD$ production through $Z$ bosons off their mass shell, which changes the rate by less than 6\% except within 0.5\,GeV of the end point. For the HL-LHC we scale the expected limit on the branching ratio to 3\,ab$^{-1}$ and solve again for $\kappa$, because $f_\gamma$ depends on it. At constant acceptance the reach in $\kappa$ improves by a factor of 6.9 in the background-free case and by 2.6 in the background-dominated case. The background-free case is optimistic, because the present dimuon spectra contain background.

Our recast sets no limit for $M_C$ between 8.2 and 11.9\,GeV, around the $\Upsilon$ resonances. Up to 10\,GeV the DELPHI estimate above would be the strongest constraint in this window, if the efficiency for our final states were as high as for heavy neutral leptons. An earlier CMS search for displaced dimuons in the standard data streams covers masses from 10 to 60\,GeV~\cite{CMS:2024qxz}. We emulate only its 2022 trigger for muons above 16 and 10\,GeV, without the other triggers of that search, and compare with $H\to Z_DZ_D$ in the same way. Its 2022 data then give about $1\times10^{-5}\GeV^{-1}$ between 10 and 12\,GeV. Above 12\,GeV the limit from these data is weaker than our recast. Our comparison does not include two ATLAS searches. The search for prompt multilepton $Z$ decays~\cite{ATLAS:2023jyp} would apply only where $C$, $D$ and $C'$ all decay promptly. The displaced-vertex search with lepton pairs~\cite{ATLAS:2026riv} requires a vertex mass above 12\,GeV and interprets its results for particles of 100\,GeV and above. We have not estimated its sensitivity to dark vectors above 12\,GeV.

\subsection{Kinetic mixing and Belle~II}

Bounds on $\epsilon$ for $C$ come from dark-photon searches, which we take from the compilation of ref.~\cite{Kling:2021fwx}. In our mass range it combines the beam dumps E137, CHARM, NuCal and NA62, the searches at BaBar, KLOE, A1 and LHCb, and the bound from SN1987A. We leave out one further region of the compilation, at $\epsilon$ above about $5\times10^{-5}$, because we could not identify its source. In that compilation the range between $10^{-9}$ and $10^{-5}$ is open for $M_C$ above about 0.6\,GeV. Below it, beam-dump and other searches exclude $\epsilon$ in a band that starts near $10^{-7}$. If $C$ has a relic abundance, big-bang nucleosynthesis requires it to decay within about 0.1\,s, which needs only $\epsilon\gtrsim10^{-10}$ at these masses~\cite{Berger:2016vxi}.

Belle~II with 50\,ab$^{-1}$~\cite{Belle-II:2018jsg} can test $\kappa$ through $e^+e^-\to\gamma^*\to CD$. We estimate that it would produce three $CD$ events at $\kappa/M_C\simeq3\times10^{-7}\GeV^{-1}$. This estimate ignores the acceptance, so the true Belle~II limit on $\kappa/M_C$ is weaker. A realistic estimate would need the trigger and displaced-vertex acceptance of Belle~II~\cite{Duerr:2019dmv}. The process is open only for $M_C+M_D<10.58\GeV$.

Figure~\ref{fig:reachkM} omits the $\Upsilon$ and $B$ bounds, the L3 limit and the estimate from the earlier CMS search. Figure~\ref{fig:reacheps} shows the dark-photon bounds on $C$.

\section{Projected sensitivity at Tera-\texorpdfstring{{\protect\boldmath$Z$}}{Z}}
\label{sec:reach}

\subsection{Expected limits}

We quote expected exclusion limits at 95\% CL, obtained with the CL$_s$ method~\cite{Read:2002hq}. The partial widths that we use are proportional to $\kappa^2$ or independent of $\kappa$, so the limits apply to $|\kappa|$. We treat SR2 as a counting experiment with a known background of two events. A parameter point is excluded when it predicts at least 4.8 signal events. Without background it must predict at least 3.0 signal events. We use this number for SR1. With 10 background events, a point must predict at least 8.1 signal events. Along each Tera-$Z$ curve and for all limits in tables~\ref{tab:comp} and~\ref{tab:bench} we recompute the branching ratio, $f_\gamma$, $c\tau_D$ and the acceptance at every value of $\kappa$, because all of them depend on $\kappa$. Where we rescale a limit at fixed acceptance instead, we say so.

\begin{figure}[t]
\centering
\includegraphics[width=0.7\textwidth]{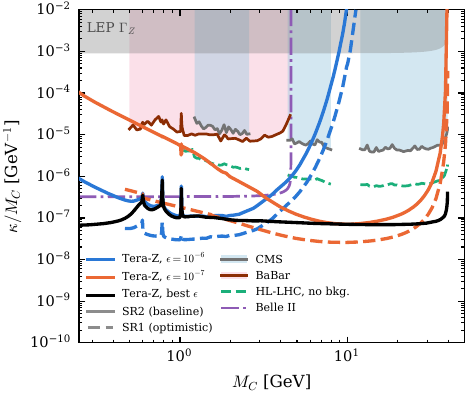}
\caption{Expected 95\% CL exclusion in $\kappa/M_C$ at Tera-$Z$ for $\epsilon=10^{-6}$ (blue), $10^{-7}$ (orange) and the best $\epsilon$ at each mass (black), for $\Delta/M_C=0.3$ and a vertex efficiency of 0.6. Solid lines use SR2, our baseline, with two background events. Dashed lines use SR1 with the weak-decay background alone, which assumes that the background from the detector material can be removed. The gray line is our recast of the CMS displaced-dimuon search~\cite{CMS:2026zui} at the best $\epsilon$, with gaps where $M_C$ lies in a vetoed window. The region above it is shaded in light blue. Inside these windows the observed recast sets no limit at the plotted masses. The solid brown line is our recast of the BaBar search~\cite{BaBar:2015jvu} at 90\% CL and at the best $\epsilon$. The region above it is shaded in pink. A point in the two shaded regions is excluded for $\epsilon$ at its best value, and not for every $\epsilon$. The dashed green line is the background-free extrapolation of the CMS recast to 3\,ab$^{-1}$. The dash-dotted line marks three produced $CD$ events at Belle~II. The gray region at the top corresponds to an assumed allowance of 3\,MeV in the LEP $Z$ width.}
\label{fig:reachkM}
\end{figure}

Figure~\ref{fig:reachkM} shows the reach in $\kappa/M_C$ for $\epsilon=10^{-6}$, $\epsilon=10^{-7}$ and the best $\epsilon$ at each mass. All curves are for $\Delta/M_C=0.3$. Each fixed value of $\epsilon$ covers a mass window. At large mass $C$ becomes prompt, because its width grows as $\epsilon^2M_C$. The decay $Z\to CD$ closes when $M_C+M_D=(2+\Delta/M_C)M_C$ reaches $m_Z$, at $M_C \simeq 40\GeV$. The two leptons from the decay of $C$ have an invariant mass equal to $M_C$, so below $M_C=0.25\GeV$ the vertex of $C$ fails the LL0.25 requirement and the curves end. For $\epsilon=10^{-6}$ dark-photon searches already exclude masses of $C$ below 0.5\,GeV, and for $\epsilon=10^{-7}$ below 0.37\,GeV~\cite{Kling:2021fwx}.

At the best $\epsilon$ Tera-$Z$ reaches $\kappa/M_C$ between about $7\times10^{-8}$ and $1.1\times10^{-7}\GeV^{-1}$ for $M_C$ from 1.1 to 36\,GeV. Below 1.2\,GeV a vertex passes the selection only when the dark vector decays to a lepton pair, because hadronic vertices need a larger mass. The $\rho$, $\omega$ and $\phi$ resonances raise the hadronic width and weaken the limit. Below 1.1\,GeV the limit lies between $7\times10^{-8}$ and $2.4\times10^{-7}\GeV^{-1}$, except where $M_C$ or $M_D$ is within about 10\,MeV of the $\omega$ or $\phi$ mass. These masses give the narrow peaks in figure~\ref{fig:reachkM}. Close to the end point of $Z\to CD$ the limit weakens, to about $4\times10^{-7}\GeV^{-1}$ at the last scanned mass, within 0.05\,GeV of the end point. The data at 94\,GeV would extend the mass range to about 41\,GeV, which we do not use. The UV example of appendix~\ref{app:uv}, with one copy of its fermions, allows couplings at this level only for $M_C$ above about 3.4\,GeV.

The figure shows the two signal regions separately, SR1 only at fixed $\epsilon$. With the weak-decay background alone and at the best $\epsilon$, SR1 would reach between $2.5\times10^{-8}$ and $3.2\times10^{-8}\GeV^{-1}$ from 1.1 to 36\,GeV. This assumes that the background from the detector material can be removed. The SR1 curves end at $M_C=0.46\GeV$, where $M_D$ reaches 0.6\,GeV. The dilepton mass of a vertex cannot exceed the mass of the dark vector that decays there, and the HAD2.0 threshold is much higher. Below this point no vertex passes the LL0.6 or HAD2.0 requirement of SR1. Only SR2, which uses LL0.25, covers these masses. At fixed $\epsilon$ the SR2 curves lie higher than the SR1 curves by a median factor of 4.0 for $\epsilon=10^{-6}$ and 5.5 for $\epsilon=10^{-7}$.

Other splittings give similar limits. For $M_C$ between 1 and 10\,GeV, changing $\Delta/M_C$ from 0.01 to 2 changes the limit by at most a factor of 1.8 away from the $\omega$ and $\phi$ resonances, both at $\epsilon=10^{-7}$ and at the best $\epsilon$. Over this range $f_\gamma$ grows from almost zero to almost one. The event can have two displaced vertices in both cases, with the second one from $D$ when it decays directly and from $C'$ when $D\to C'\gamma$. About half of the change comes from the rate of $Z\to CD$, which at fixed $\kappa/M_C$ falls by a factor of about 2 as $M_D$ grows. Larger splittings also move the end point of $Z\to CD$ to lower masses, to 30\,GeV for $\Delta/M_C=1$, and weaken the limit near it.

\subsection{Comparison with other searches}

The LHC and BaBar curves use the best $\epsilon$ at each mass and compare directly with the black Tera-$Z$ curve. The other Tera-$Z$ curves hold $\epsilon$ fixed. At a fixed $\epsilon$ the LHC limit is weaker than shown. Dark-photon searches do not exclude the best values of $\epsilon$ for Tera-$Z$, CMS or BaBar. When $M_C$ lies in a vetoed window, only the dimuon from $D$ can contribute to the recast. Once $D\to C\gamma$ dominates, the number of direct $D$ decays no longer grows with $\kappa$. At the plotted masses only the background-free extrapolation then sets a limit inside the windows, near the upper edge of the lightest one.

Table~\ref{tab:comp} gives the numbers for Tera-$Z$ at $\epsilon=10^{-7}$ and at its best $\epsilon$. With each search at its best $\epsilon$, the Tera-$Z$ limit on $\kappa/M_C$ is stronger than the CMS recast by a factor between 56 and 125. It is stronger than the HL-LHC extrapolations, which like ours are expected limits, by a factor between 8 and 52, depending on the mass and on the background assumed. With Tera-$Z$ at $\epsilon=10^{-7}$ these factors are 10 to 54 and 1.6 to 19. For $M_C$ above about 1\,GeV the Tera-$Z$ limit is stronger than the BaBar limit by a factor of at least 70, with both at their best $\epsilon$.

The Belle~II line in figure~\ref{fig:reachkM} is the estimate of section~\ref{sec:constraints}. It counts produced events and assumes that Belle~II detects all of them, so a real search would be weaker. The line rises near 4.6\,GeV, where $M_C+M_D$ reaches the collision energy. Between 1.1\,GeV and this mass the Tera-$Z$ limit at the best $\epsilon$ is stronger than this line by a factor of at least about three.

\begin{table}[t]
\centering
\renewcommand{\arraystretch}{1.15}
\begin{tabular}{cccccc}
\hline
$M_C$ & \multicolumn{2}{c}{Tera-$Z$} & CMS & \multicolumn{2}{c}{HL-LHC}\\
{[GeV]} & $\epsilon=10^{-7}$ & best $\epsilon$ & & no bkg. & bkg.\\
\hline
1.89 & 120 & 9.1 & 1140 & 190 & 470\\
4.73 & 13 & 7.7 & 717 & 98 & 250\\
14.3 & 8.0 & 6.9 & 383 & 56 & 150\\
20.6 & 12 & 6.9 & 420 & 59 & 160\\
29.8 & 41 & 7.5 & 456 & 65 & 170\\
\hline
\end{tabular}
\caption{95\% CL limits on $\kappa/M_C$ in units of $10^{-8}\GeV^{-1}$ for $\Delta/M_C=0.3$. The Tera-$Z$ columns give expected limits of SR2 at $\epsilon=10^{-7}$ and at the best $\epsilon$. The CMS column is our recast of the observed limits. The HL-LHC columns scale the expected limits to 3\,ab$^{-1}$ without and with background. The LHC columns also use the best $\epsilon$.}
\label{tab:comp}
\end{table}

\subsection{Benchmarks and detector assumptions}

Table~\ref{tab:bench} lists five points on the exclusion boundary, all with $\Delta/M_C=0.3$. At the boundary between 44 and 203 $CD$ events are produced, and SR2 accepts 2 to 11\% of them. Of the events with both vertices beyond 6\,cm, the layer veto alone keeps 67 to 74\%. Of the remaining events the vertex selection keeps 56 to 79\% at four of the points and 36\% at $(M_C, M_D) = (1,1.3)\GeV$. At this point the hadronic decays of both dark vectors rarely pass the mass cut, and mainly their lepton decays count. The vertex efficiency then keeps 36\%, and the opposite-hemisphere requirement keeps every event.

\begin{table}[t]
\centering
\renewcommand{\arraystretch}{1.15}
\footnotesize
\setlength{\tabcolsep}{2.5pt}
\begin{tabular}{ccccccccc}
\hline
$(M_C,M_D)$ & $\epsilon$ & $\kappa/M_C$ & $N_{CD}$ & $c\tau_C$ & $c\tau_D$ & $f_\gamma$ & $A_{\rm SR2}$ (A, B) & $\kappa/M_C$, 10 bkg.\\
{[GeV]} & & [GeV$^{-1}$] & & [m] & [m] & & & [GeV$^{-1}$]\\
\hline
(0.4, 0.52) & $3\times10^{-6}$ & $8.4\times10^{-8}$ & 63 & 0.010 & 0.0067 & $<10^{-3}$ & 0.077 (0.077, $<10^{-5}$) & $1.1\times10^{-7}$\\
(1, 1.3) & $10^{-6}$ & $1.1\times10^{-7}$ & 111 & 0.025 & 0.019 & 0.003 & 0.044 (0.043, $<10^{-4}$) & $1.4\times10^{-7}$\\
(3, 3.9) & $3\times10^{-7}$ & $8.8\times10^{-8}$ & 69 & 0.072 & 0.036 & 0.093 & 0.070 (0.064, 0.006) & $1.1\times10^{-7}$\\
(10, 13) & $10^{-7}$ & $7.0\times10^{-8}$ & 44 & 0.12 & 0.014 & 0.85 & 0.11 (0.005, 0.105) & $9.1\times10^{-8}$\\
(30, 39) & $10^{-8}$ & $1.7\times10^{-7}$ & 203 & 3.8 & $1.0\times10^{-4}$ & $>0.999$ & 0.024 ($<10^{-20}$, 0.024) & $2.2\times10^{-7}$\\
\hline
\end{tabular}
\caption{Benchmark points on the expected exclusion boundary. Listed are the coupling at the boundary for two background events, the number $N_{CD}$ of produced $CD$ events, the proper decay lengths, the branching ratio $f_\gamma$ of $D\to C\gamma$ including the Dalitz decays $D\to C\ell^+\ell^-$, the acceptance of SR2 including the vertex efficiency and its split into topologies A and B, and the coupling at the boundary for 10 background events.}
\label{tab:bench}
\end{table}

The detector assumptions that we can vary change the limit by a factor of at most about 1.5, except for the size of the fiducial region. Ten background events instead of two weaken it by a factor of 1.3. We use a vertex efficiency of 0.6. An efficiency of 0.4 would weaken the limit by a factor of 1.5, and 0.8 would improve it by a factor of 1.3, because the signal in SR2 grows as the square of the efficiency. At fixed acceptance the limits for another efficiency follow by rescaling. The smaller fiducial region for CLD costs a factor of 3 below 3\,GeV, where the decay lengths are long, and less than 3\% above 20\,GeV. We compare the two regions at $\epsilon=10^{-7}$ and without the layer veto, because the layers of the two detectors differ. With $10^3$ background events and the same acceptance the limit would weaken by a factor of 3.6.

\subsection{Dependence on the kinetic mixing}

\begin{figure}[t]
\centering
\includegraphics[width=0.7\textwidth]{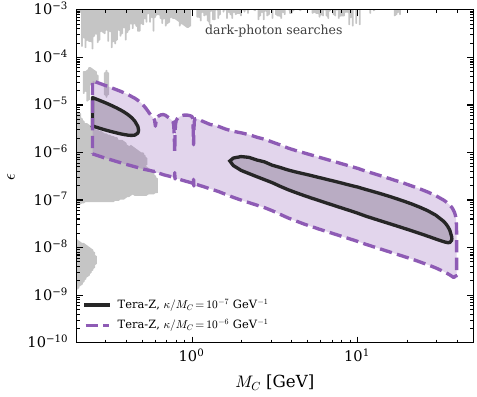}
\caption{Expected 95\% CL exclusion in the $(M_C,\epsilon)$ plane at Tera-$Z$ for $\kappa/M_C=10^{-7}\GeV^{-1}$ (black, solid) and $10^{-6}\GeV^{-1}$ (purple, dashed), for $\Delta/M_C=0.3$. The shaded regions inside the lines are excluded. The gray regions are excluded for $C$ by dark-photon searches, from the compilation of ref.~\cite{Kling:2021fwx}.}
\label{fig:reacheps}
\end{figure}

Figure~\ref{fig:reacheps} shows the excluded range of $\epsilon$ at fixed $\kappa/M_C=10^{-7}\GeV^{-1}$ and $10^{-6}\GeV^{-1}$. When $\kappa$ grows by a factor of 10, the lower edge falls by a factor of about 4. It falls more slowly than $1/\kappa$ because both dark vectors must decay in the tracker. The upper edge is set by the minimum radius and moves up by a factor of 2 to 3 over most of the mass range. Both excluded regions start at $M_C=0.25\GeV$, where the lepton pairs from $C$ pass the mass cut of SR2, and close near the end point of $Z\to CD$.

For $\kappa/M_C=10^{-7}\GeV^{-1}$ the excluded region has a gap for $M_C$ between 0.48 and 1.7\,GeV. In it SR2 expects fewer than 4.8 signal events at every $\epsilon$. Below 1.2\,GeV only lepton pairs pass the selection, and near the $\rho$, $\omega$ and $\phi$ masses few decays give such pairs. Up to 2\,GeV only a part of the hadronic decays passes the mass cut. From 0.9\,GeV to the end of the gap, and more than 20\,MeV away from the $\phi$ mass, the limit at the best $\epsilon$ is at most 14\% above $10^{-7}\GeV^{-1}$. For $\kappa/M_C=10^{-6}\GeV^{-1}$ the number of produced $CD$ events is 100 times larger and there is no gap. Dark-photon searches have not yet covered these regions, except below about 0.6\,GeV.

So far $C$ and $D$ have the same kinetic mixing. Table~\ref{tab:epsratio} varies the mixing $\epsilon_D$ of $D$ at fixed mixing $\epsilon_C$ of $C$. For light dark vectors $D$ decays mostly through its mixing. If $\epsilon_D$ is much smaller or larger than $\epsilon_C$, $D$ decays outside the tracker or too close to the beam line, and the limit weakens. At $M_C=10\GeV$ a smaller $\epsilon_D$ costs nothing, because $D\to C\gamma$ replaces the direct decay. At 30\,GeV this decay dominates at every ratio in the table, and the limit does not depend on $\epsilon_D$.

\begin{table}[t]
\centering
\renewcommand{\arraystretch}{1.15}
\begin{tabular}{ccccccc}
\hline
 & & \multicolumn{5}{c}{$\epsilon_D/\epsilon_C$}\\
$M_C$ [GeV] & $\epsilon_C$ & 0.1 & 0.3 & 1 & 3 & 10\\
\hline
1 & $10^{-6}$ & 39 & 22 & 11 & 16 & 150\\
3 & $3\times10^{-7}$ & 13 & 12 & 8.8 & 15 & 51\\
10 & $10^{-7}$ & 6.6 & 6.6 & 7.0 & 9.3 & 15\\
30 & $10^{-8}$ & 17 & 17 & 17 & 17 & 17\\
\hline
\end{tabular}
\caption{Expected 95\% CL limits of SR2 on $\kappa/M_C$ in units of $10^{-8}\GeV^{-1}$ when the kinetic mixings of $C$ and $D$ differ, for $\Delta/M_C=0.3$ and two background events.}
\label{tab:epsratio}
\end{table}

\subsection{Limits for other models}

\begin{figure}[t]
\centering
\includegraphics[width=0.7\textwidth]{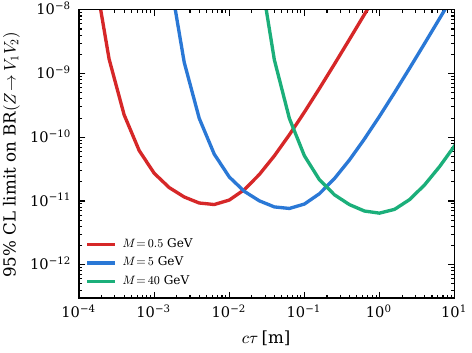}
\caption{Expected 95\% CL limit on $\mathrm{BR}(Z\to V_1V_2)$ at Tera-$Z$ for two distinct vectors $V_1$ and $V_2$ of nearly equal mass $M$ (0.5, 5 and 40\,GeV) and proper decay length $c\tau$ that decay through kinetic mixing. Production is isotropic and there is no cascade. The selection is SR2 with two background events, the layer veto and a vertex efficiency of 0.6.}
\label{fig:modind}
\end{figure}

To make the reach reusable for other models, figure~\ref{fig:modind} gives the expected limit on $\mathrm{BR}(Z\to V_1V_2)$ for two distinct vectors $V_1$ and $V_2$ of nearly equal mass and equal proper decay length that decay through kinetic mixing. Their mass difference is negligible in the kinematics but much larger than their widths, so they decay independently. The vectors are produced isotropically and do not cascade. The selection, efficiency and background are those of SR2. For masses between 1 and 40\,GeV, away from the $\phi$ resonance, the best limit is between $6\times10^{-12}$ and $1.8\times10^{-11}$. It is reached at proper decay lengths that grow with the mass, from about 1\,cm at 1\,GeV to about 1\,m at 40\,GeV, because heavier vectors are less boosted.

\section{Distinguishing two hypercharge portals}
\label{sec:opdim}

\begin{figure}[t]
\centering
\includegraphics[width=\textwidth]{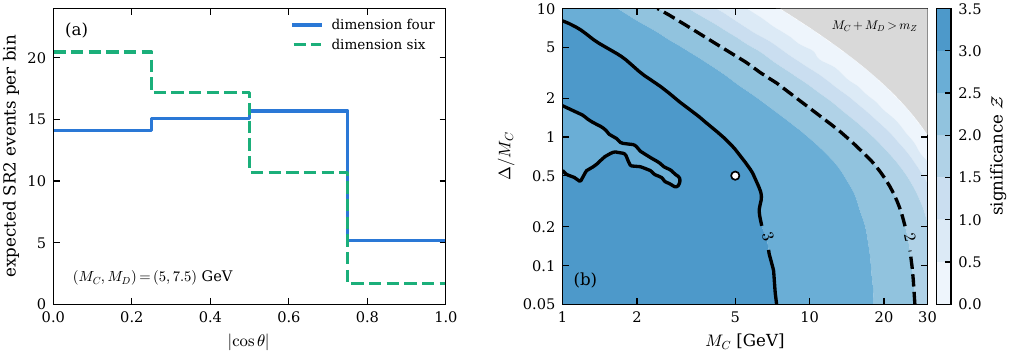}
\caption{Comparison of the two hypotheses with the production angle for 50 expected SR2 events. (a) Expected events per bin of $|\cos\theta|$ at $(M_C,M_D)=(5,7.5)\GeV$ for the dimension-four hypothesis (solid) and for the dimension-six hypothesis fitted to it (dashed). (b) Expected significance $\mathcal{Z}$ of the comparison. The lines mark $\mathcal{Z}=3$ (solid) and $\mathcal{Z}=2$ (dashed), and the dot marks the point of panel (a). In the gray region the decay $Z\to CD$ is closed. The laboratory decay length of $C$ is 0.3\,m.}
\label{fig:opdim}
\end{figure}

Suppose that two displaced vertices establish $Z\to CD$. The transition can come from the Chern--Simons operator~\eqref{eq:op}, which has dimension four, or from an interaction of the field strengths of $C$ and $D$ that produces the same visible final states. As a benchmark of the second kind we take the dimension-six operators of ref.~\cite{Aebischer:2022wnl},
\begin{equation}
\mathcal{L}_6=\frac{c_B}{\Lambda^2}B_{\mu\nu}C^{\nu\alpha}D_{\alpha}{}^{\mu}+\frac{\tilde c_B}{\Lambda^2}\tilde B_{\mu\nu}C^{\nu\alpha}D_{\alpha}{}^{\mu},
\label{eq:dim6}
\end{equation}
where $C_{\mu\nu}$ and $D_{\mu\nu}$ are the field strengths of the two vectors and $\tilde B_{\mu\nu}$ is the dual of $B_{\mu\nu}$. The coefficients $c_B$ and $\tilde c_B$ are dimensionless, and $\Lambda$ is the scale of new physics. We set $c_B=\tilde c_B=1$ and leave $\Lambda$ free. The width of $D\to C\gamma$ for these dimension-six operators is given in eq.~(3.3) of ref.~\cite{Aebischer:2022wnl}. We add the same kinetic mixing for $C$ and $D$ as in the dimension-four case, so that both dark vectors decay visibly.

The two hypotheses predict different distributions of the production angle $\theta$ between $C$ and the beam axis in the $Z$ rest frame,
\begin{equation}
\frac{dN}{d\cos\theta}\propto1+\alpha\cos^2\theta.
\end{equation}
For the dimension-four hypothesis $\alpha=(R-2)/(R+2)$ with $R=E_C^2/M_C^2+E_D^2/M_D^2$. It falls from $+0.97$ at $(M_C,M_D)=(5,7.5)\GeV$ to $+0.65$ at $(20,22)\GeV$. For the dimension-six hypothesis we compute $\alpha$ from the explicit amplitudes and find $-0.99$ and $-0.89$ at the same points. For light dark vectors the two distributions approach $1+\cos^2\theta$ and $\sin^2\theta$. $C$ and $D$ are back to back, so the direction from the interaction point to either of their vertices gives $|\cos\theta|$. A $C'$ vertex gives it approximately, because at our benchmarks $C'$ stays close to the direction of $D$. For larger splittings $C'$ can move far from this direction or even backward. We therefore use the true direction from the interaction point to the vertex and apply the opposite-hemisphere requirement at every point of figure~\ref{fig:opdim}(b). The direction of $C'$ also depends on the polarization of $D$. We include this spin correlation for both hypotheses.

We divide $|\cos\theta|$ into four equal bins between 0 and 1 and use one randomly chosen vertex of each event. As data we take the event numbers that the dimension-four hypothesis predicts in SR2, with 50 events in total and the $\epsilon$ that gives $C$ a laboratory decay length of 0.3\,m. We fit both hypotheses to these data with a binned Poisson likelihood. The coupling, $\kappa$ or $\Lambda$, and the total number of events are free in each fit, so only the shape of the distribution separates the hypotheses. If $L_4$ and $L_6$ are the maximum likelihoods of the two fits, the expected significance is $\mathcal{Z}=\sqrt{-2\ln(L_6/L_4)}$. Because the total number of events is free, $\Lambda$ affects the dimension-six fit only through the lifetime and the branching ratios of $D$. At some masses the best-fit $\Lambda$ is so small that the width of $Z\to CD$ would exceed the 3\,MeV of section~\ref{sec:constraints}. Excluding such values of $\Lambda$ changes $\mathcal{Z}$ by less than 0.02.

Figure~\ref{fig:opdim}(a) shows the two distributions at $(5,7.5)\GeV$. The dimension-six fit puts 20 of the 50 events in the most central bin of $|\cos\theta|$ and fewer than 2 in the most forward one. The dimension-four hypothesis has 14 and 5 in these two bins. Figure~\ref{fig:opdim}(b) shows the significance as a function of the masses. It is between 2.6 and 3.3 for $M_C$ from 1 to 12\,GeV and $\Delta/M_C$ up to 0.5. It decreases toward the end point $M_C+M_D=m_Z$, where the two distributions become more similar. Near $M_C=1\GeV$ and $\Delta/M_C=1$ it is about 2.6, because $D$ has a laboratory decay length of about 5\,cm there and the minimum radius of 6\,cm removes many forward events. The same effect keeps it slightly below 3 in a narrow band up to $M_C$ of about $3\GeV$. Pseudo-experiments at four points agree with these values within 2\%.

These values assume a known angular acceptance and no background. Independent uncertainties of 20\% in the four bins lower $\mathcal{Z}$ by up to 0.4, and two background events also lower it by up to 0.4. Fifty SR2 events need $\kappa/M_C$ between $2.1\times10^{-7}$ and $4.9\times10^{-7}\GeV^{-1}$ for $M_C$ from 1 to 20\,GeV, away from the $\phi$ resonance, and $\Delta/M_C$ up to 0.5. These couplings are about 3 times larger than the smallest ones that Tera-$Z$ can exclude at the same $\epsilon$. We compared six mass points in this range with our CMS and BaBar recasts for $\Delta/M_C=0.3$ at the same $\epsilon$. At each of them the CMS or BaBar limit is more than 20 times higher than the coupling that gives 50 events. In the UV example of appendix~\ref{app:uv} such couplings are possible only for $M_C$ above about 9\,GeV. Larger splittings need larger couplings, up to about $7\times10^{-7}\GeV^{-1}$ where $\mathcal{Z}$ exceeds 2.

A preference for the dimension-four hypothesis over this benchmark would not identify a Chern--Simons term in general, because mixtures or other coefficients could give other angular distributions. The two hypotheses also predict different relations between the rate of $Z\to CD$ and the lifetime of $D$. We do not use these relations, because they require the absolute efficiency, which is the fraction of all $CD$ events that SR2 selects.

\section{Discussion}
\label{sec:discussion}

The reach rests on two assumptions that a full simulation must test. The first is the vertex efficiency. We take it flat at 0.6 per vertex and vary it between 0.4 and 0.8. The true efficiency depends on radius, opening angle and track multiplicity. The hardest case is a light dark vector with a large boost. At $M_C=0.3\GeV$ and $p=45\GeV$ the opening angle is about 13\,mrad. Tracks from a decay at 10\,cm then have impact parameters near 0.7\,mm and separate by about 1.3\,mm after a further 10\,cm. Whether the vertex is found at that level needs a hit-level simulation. The second assumption is the background of two events in SR2, which comes from an order-of-magnitude estimate of interactions in the tracker material. Section~\ref{sec:bkg} lists what is missing. The same estimate gives about $2\times10^4$ events in SR1. For this reason we base the limits on SR2. A full simulation could show how well the direction and quality of a vertex reject these interactions. If they can be removed, SR1 improves the limits by a factor of about three.

The LHC comparison rests on our recast of a published search. Its efficiency model reproduces the published CMS benchmarks bin by bin, but it does not simulate the CMS detector. Even a factor of two in the efficiency would leave the present LHC limit about a factor of 40 above the Tera-$Z$ reach, with both at their best $\epsilon$.

The comparison of the two portals is the most model-dependent part. It needs only the vertex directions and a known angular acceptance, in particular in the most forward bin. The comparison is between two specified hypotheses, and a more general set of Wilson coefficients, or a mixture with the Chern--Simons term, would need its own study.

We do not use three signatures that would add signal or information. Events in which $C$ decays promptly and $D$ decays to $C\gamma$ give a non-pointing photon with a prompt dilepton pair. Events with only one long-lived dark vector inside the tracker and a photon or missing energy are not counted in SR2. The angular distribution of the $C'$ in $D$ decays differs between operators and could add to the test of section~\ref{sec:opdim}.

Without kinetic mixing the effective theory is unchanged when $C$ and $D$ both change sign, so $C$ is stable. For small splittings $D$ can still be long-lived, and the signal becomes a displaced photon or a soft charged pair with missing energy.

The heavy fermions of the UV completion are electrically charged, and some of them are stable. Appendix~\ref{app:uv} discusses the limits on them from colliders and cosmology. These limits do not affect the effective-theory results.

\section{Conclusions}
\label{sec:conclusions}

The Chern--Simons portal produces pairs of dark vectors in $Z$ decays at a rate proportional to $\kappa^2(M_C^{-2}+M_D^{-2})$ for light dark vectors. When the dark vectors also mix weakly with hypercharge, they can decay at macroscopic distances. FCC-ee at the $Z$ pole can then search for two displaced vertices without prompt tracks, with fewer than 0.05 background events from SM weak decays and about one from interactions in the tracker material. The second number is an order-of-magnitude estimate, and we include two events in the limits. With two background events, $M_D=1.3M_C$ and the most favorable kinetic mixing, the expected 95\% CL limit on $\kappa/M_C$ lies between $7\times10^{-8}$ and $1.1\times10^{-7}\GeV^{-1}$ for $M_C$ between 1.1 and 36\,GeV. At the masses of table~\ref{tab:comp} and with each search at its most favorable $\epsilon$, the Tera-$Z$ limits are stronger than our approximate recast of present LHC data by a factor of 56 to 125. Compared with its extrapolations to the HL-LHC the factor is 8 to 52.

If a signal is seen, about 50 selected two-vertex events could also tell the dimension-four operator from a dimension-six field-strength benchmark. Their production-angle distributions are close to $1+\cos^2\theta$ and $\sin^2\theta$. A fit to the angular distribution alone gives an expected significance between 2.6 and 3.3 for masses from 1 to 12\,GeV and splittings up to half the mass. The test compares two specified benchmarks and assumes a known angular acceptance and no background. At these splittings and for $M_C$ below about 9\,GeV it needs larger couplings than our UV example allows. A detector simulation of the displaced-vertex efficiency and the material background in the IDEA and CLD trackers is the next step.

\appendix

\section{A minimal ultraviolet completion}
\label{app:uv}

We give one anomaly-free example that produces the operator~\eqref{eq:op} with fermions that are vector-like under the SM. Two dark groups U(1)$_C$ and U(1)$_D$ are broken by Higgs fields $H_C$ and $H_D$ with charges $(1,0)$ and $(0,1)$ and vacuum expectation values $v_C$ and $v_D$. We add four Dirac fermions, $\chi_i=\chi_{iL}+\chi_{iR}$ and $\psi_i=\psi_{iL}+\psi_{iR}$ with $i=1,2$. They are singlets of color and SU(2) and have hypercharge 1 for both chiralities. Their charges under U(1)$_C$ and U(1)$_D$ are
\begin{equation}
\begin{aligned}
\chi_{1L},\chi_{2L}&:\left(\pm\tfrac12,\pm1\right),&\chi_{1R},\chi_{2R}&:\left(\mp\tfrac12,\pm1\right),\\
\psi_{1L},\psi_{2L}&:\left(\mp1,\pm\tfrac12\right),&\psi_{1R},\psi_{2R}&:\left(\mp1,\mp\tfrac12\right),
\end{aligned}
\end{equation}
where the upper signs are for $i=1$ and the lower signs for $i=2$. These charges belong to the general class of ref.~\cite{Dudas:2009uq}. Reference~\cite{Farzan:2014foo} used the same set of fermions, with axial charges twice as large and a general hypercharge, in a model of vector dark matter. The $\chi_i$ get their masses from $H_C$ and the $\psi_i$ from $H_D$ through the Yukawa terms
\begin{equation}
\begin{aligned}
\mathcal{L}_Y=&-y_{\chi_1}H_C\,\bar\chi_{1L}\chi_{1R}-y_{\chi_2}H_C^*\,\bar\chi_{2L}\chi_{2R}\\
&-y_{\psi_1}H_D\,\bar\psi_{1L}\psi_{1R}-y_{\psi_2}H_D^*\,\bar\psi_{2L}\psi_{2R}+\mathrm{h.c.}
\end{aligned}
\end{equation}
All gauge and gravitational anomalies cancel. The mixed anomaly of U(1)$_C$, U(1)$_D$ and hypercharge cancels only between the $\chi_i$ and the $\psi_i$, which get their masses from different Higgs fields. This is the origin of $\kappa$.

We parametrize the scalar fields as $H_C=(v_C/\sqrt2)\,e^{i\theta_C}$ and $H_D=(v_D/\sqrt2)\,e^{i\theta_D}$, where $\theta_C(x)$ and $\theta_D(x)$ denote the corresponding phases. The fermion mass terms thus carry phases $\pm\theta_C$ for $\chi_{1,2}$ and $\pm\theta_D$ for $\psi_{1,2}$. Integrating out the heavy fermions generates anomalous couplings between these phases and the gauge fields. At energies well below the fermion mass, a Dirac fermion with a mass phase $\pm\theta$ and a vector coupling to $V_\mu$ induces the term $\mp(\theta/32\pi^2)\,\epsilon^{\mu\nu\rho\sigma}V_{\mu\nu}V_{\rho\sigma}$, where $V_{\mu\nu}=\partial_\mu V_\nu-\partial_\nu V_\mu$. In our setup, the relevant gauge-field combinations are $V_\mu=g'B_\mu\pm g_DD_\mu$ for $\chi_{1,2}$ and $V_\mu=g'B_\mu\mp g_CC_\mu$ for $\psi_{1,2}$. Summing over the two $\chi_i$ yields
\begin{equation}
-\frac{g'g_D}{8\pi^2}\,\theta_C\,\epsilon^{\mu\nu\rho\sigma}B_{\mu\nu}D_{\rho\sigma},
\end{equation}
while the two $\psi_i$ yield
\begin{equation}
+\frac{g'g_C}{8\pi^2}\,\theta_D\,\epsilon^{\mu\nu\rho\sigma}B_{\mu\nu}C_{\rho\sigma}.
\end{equation}
These two terms are not gauge invariant, because $\theta_C$ and $\theta_D$ shift under the dark gauge transformations. All anomalies cancel in the full theory, so the complete result must be invariant. This requires a further term proportional to $\epsilon^{\mu\nu\rho\sigma}B_{\mu\nu}C_\rho D_\sigma$, and invariance fixes its coefficient. Up to total derivatives, the gauge-invariant completion of these terms takes the form~\cite{Dudas:2009uq,Antoniadis:2009ze,Anastasopoulos:2006cz}
\begin{equation}
-\frac{g'}{4\pi^2}\,\epsilon^{\mu\nu\rho\sigma}B_{\mu\nu}(\partial_\rho\theta_C-g_CC_\rho)(\partial_\sigma\theta_D-g_DD_\sigma).
\end{equation}
In unitary gauge, $\theta_C=\theta_D=0$, and the above expression reduces to the operator in eq.~\eqref{eq:op}, with
\begin{equation}
\kappa=-\frac{g_Cg_Dg'}{4\pi^2}.
\end{equation}
The overall sign of $\kappa$ depends on the conventions for $\epsilon^{0123}$ and $\gamma_5$, and no rate depends on it.
The coefficient $\kappa$ does not depend on the heavy fermion masses, so the operator does not decouple when these masses grow at fixed vacuum expectation values. This result is consistent with the general expression in eq.~(5.27) of ref.~\cite{Anastasopoulos:2006cz}. Using $M_C=g_Cv_C$ and $M_D=g_Dv_D$, we obtain
\begin{equation}
\frac{|\kappa|}{M_C}=\frac{g'M_D}{4\pi^2v_Cv_D}.
\label{eq:kMuv}
\end{equation}

The vacuum expectation values therefore set the size of the coupling. They also limit the fermion masses, which are $yv_C/\sqrt2$ or $yv_D/\sqrt2$ for a Yukawa coupling $y$. For example, $v_C=v_D=700\GeV$, $M_C=5\GeV$ and $M_D=5.5\GeV$ give $|\kappa|/M_C=1.0\times10^{-7}\GeV^{-1}$, and $y=3$ gives fermion masses of about 1.5\,TeV. The Tera-$Z$ reach at these masses, about $7.0\times10^{-8}\GeV^{-1}$, corresponds to vacuum expectation values up to about 0.84\,TeV, with fermions at 1.8\,TeV for the same $y$.

The same fermions shift the kinetic mixing of $C$ with hypercharge by $(g'g_C/12\pi^2)\allowbreak\ln(m_{\psi_1}^2/m_{\psi_2}^2)$. The shift for $D$ has the same form with $g_D$, the masses of the $\chi_i$ and the opposite sign. A dark charge conjugation that exchanges $\chi_1\leftrightarrow\chi_2$ and $\psi_1\leftrightarrow\psi_2$ forbids both shifts but allows $\kappa$. A small breaking of it gives a small $\epsilon$. For $g_C=0.01$, $\epsilon=10^{-7}$ needs a mass splitting of 0.2\% between $\psi_1$ and $\psi_2$.

The heavy fermions are electrically charged. Each carries a half-integer charge under one dark group, while all other fields carry integer charges, so the lighter $\chi_i$ and the lighter $\psi_i$ are stable. The heavier ones can decay to them only through higher-dimensional operators, such as the dimension-five operator $\bar\chi_2\chi_1(H_D^*)^2$. A relic population of such particles is excluded unless the reheating temperature lies far below their mass, or a further field with half-integer dark charge lets them decay.

At colliders, a CMS search excludes one stable singly charged fermion that couples only to the photon and the $Z$ below 1.14\,TeV~\cite{CMS:2024nhn}. We estimate the limit for four degenerate species that do not decay inside the detector. With the mass dependence of leading-order Drell--Yan production, their cross section falls to the observed limit of $7.5\times10^{-5}$\,pb at about 1.4\,TeV. Searches interpreted in other models~\cite{ATLAS:2022pib} do not apply directly.

This example covers only part of the range that we study. For fermions above 1.4\,TeV and Yukawa couplings of at most 3, the vacuum expectation values exceed 660\,GeV. Equation~\eqref{eq:kMuv} then keeps $|\kappa|/M_C$ below about $2\times10^{-8}\GeV^{-1}$ times $M_D$ in GeV. This ceiling lies above the reach of SR2 only for $M_C$ above about 3.4\,GeV. It lies above the coupling that gives 50 selected events (section~\ref{sec:opdim}) only above about 9\,GeV for $\Delta/M_C$ up to 0.5. Lighter dark vectors would need several copies of these fermions or another completion. Related models with Chern--Simons terms appear in refs.~\cite{Antoniadis:2009ze,Dudas:2012pb,Arcadi:2017jqd,Choi:2017zww}. A term with a third dark vector can be transferred to hypercharge by Stueckelberg mass mixing~\cite{Kors:2004dx}.

\section{Background method}
\label{app:bkg}

\subsection{Weak decays}

For each weakly decaying particle $i$ in a generated event we compute the probability $q_i$ that it decays inside the tracker at $r_{xy}>r_{\min}$ and that its own tracks pass the vertex requirements. Its own tracks descend from it without another weak decay in between. For a particle produced at the interaction point, $q_i$ is an exponential integral along its direction. For a particle produced in the decay of one or two weakly decaying parents, the sum of the flight lengths must exceed the distance to $r_{\min}$. This neglects the angles between the particle and its parents.

The probability of at least one vertex in a hemisphere is $1-\prod_i(1-q_i)$. For heavy-flavor decays beyond a few centimeters this is an upper bound, because the decays of a particle and of its daughter are positively correlated through the common flight. Vertices in opposite hemispheres come from different primary hadrons with independent flights, so we multiply the two hemisphere probabilities in each event.

The yields are sums of event weights $w$. Their statistical precision follows from the effective number of events $(\sum w)^2/\sum w^2$, which is small when a few events with large weights dominate. Before the prompt-track veto this number is 19 in SR2 and 44 in SR1, and the largest single event contributes about 15\% of the yield in both. In SR1 this event has a $D^\pm$ decay and prompt tracks, so the veto removes it. The remaining SR1 yield is about 120 times smaller, but it is spread over about 3000 events with $B$ hadrons, and the largest contributes only 2\%. The effective number therefore rises to 180. The SR2 yield of $8\times10^{-5}$ events after the veto comes mostly from a single generated event.

With a minimum radius of 5\,cm instead of 6\,cm in SR2, the weak decays would give $1.4\pm0.2$ background events before the prompt-track veto, 30 times more than at 6\,cm, and $0.006\pm0.004$ after it. The signal at our benchmarks is between 2\% and 7\% smaller at 6\,cm than at 5\,cm.

In SR1 the leading vertices before the prompt-track veto come from two sources. Decays of $D^\pm$ to a charged pion and a $\rho$, $\omega$ or $\phi$ that decays to $\ell^+\ell^-$ pass LL0.6 when the pion is softer than 1\,GeV. We did not enhance these rare decays in the generation, and a single event gives most of their yield. Decays of $B$ hadrons pass HAD2.0. A $B$ hadron and its charm daughter may be reconstructed as one vertex. We include this case as an upper estimate, with no requirement on their distance, and it triples the SR1 yield before the veto.

A charged kaon that decays in flight counts as one track of the vertex that produces it. Lepton pairs from kaon decays can pass only LL0.25. The largest source is a Dalitz decay of a neutral pion, either in $K^\pm\to\pi^0e^\pm\nu$ or from both pions in $K_S\to\pi^0\pi^0$. The two leptons of the vertex come from different decays, because the mass of a single Dalitz pair is below the pion mass. A dedicated \textsc{Pythia} sample gives about $4\times10^4$ such vertices with a momentum above 15\,GeV beyond 6\,cm, and about the same number beyond 10\,cm. No event with two of them survives in the sample. If the two hemispheres were independent, we would expect about $10^{-4}$ such events at Tera-$Z$. A cut at 5\,GeV would leave 30 times more vertices, and events with two of them would give about 0.1 background events. A kaon vertex opposite to a charm vertex gives fewer than 0.01 events.

The fragmentation of the generator is harder than the measured one. The mean energy fraction of $D^{*\pm}$ mesons in $Z\to c\bar c$ events is 0.52, while the measured value is $0.488\pm0.008$~\cite{ALEPH:1999syy}. For $b$ hadrons it is 0.73, while the measured value is $0.699\pm0.011$~\cite{DELPHI:2011aa}. The generator also produces a $D^\pm$ meson from 29\% of the charm quarks, while the measured fraction is 22.5\%~\cite{Gladilin:2014tba}.

\subsection{Interactions in the detector material}

We generate $1.2\times10^7$ $Z\to q\bar q$ events. Only 438 of them have no prompt track and pass the prompt-track veto. We simulate the interactions in the material only for these events, because the veto rejects all others. Every hadron with a momentum above 3\,GeV can interact along its straight path from the interaction point. We treat hadrons from the decays of $K_S$ and $\Lambda$ as if they also came from there. The nuclear cross sections and the final states come from ref.~\cite{Sjostrand:2021dal}. We generate each collision 60 times and use the fraction that passes the vertex selection as a weight. With both vetoes the effective number of events in SR2 is 12, and the largest event contributes 14\% of the yield. The yields without a veto come from a separate sample of 4500 events, and the effect of missed prompt tracks from a separate sample of $9.6\times10^6$ events.

The tracker model has silicon layers and disks of 0.5\% of a radiation length each, a chamber wall of 0.1\%, and air between them. The drift chamber contains 90\% helium and 10\% isobutane with a density of $3.9\times10^{-4}$\,g/cm$^3$. We average its tungsten and aluminum wires over the volume, which adds $1.2\times10^{-4}$\,g/cm$^3$. The positions, the gas mixture, the number of wires and the diameter of the aluminum wires are those of IDEA~\cite{FCC:2025lpp,IDEAStudyGroup:2025gbt}. The thickness of each layer, the air and the 20\,$\mu$m diameter of the tungsten wires are our assumptions.

\acknowledgments
This work was supported in part by the National Science and Technology Council (NSTC), the
Ministry of Education (Higher Education Sprout Project NTU-114L104022-1), the National Center for Theoretical Sciences of Taiwan (VQT), and
the Vietnam National Foundation for Science and Technology Development (NAFOSTED) under grant number NAFOSTED-TT-NCB-DL-2026-066 (VQT, DVL).
Parts of the derivations, the numerical work and the manuscript drafting were assisted by AI tools (Anthropic's Claude Opus 5.6 and OpenAI's GPT-6.3). The authors checked the results and are fully responsible for the work.

\bibliographystyle{JHEP}
\bibliography{refs}

\end{document}